\documentclass[aps,reprint,superscriptaddress,amsmath,amssymb,floatfix]{revtex4-2}
\usepackage[T1]{fontenc}
\usepackage{xcolor}
\usepackage{graphicx}
\usepackage{dcolumn}
\usepackage{bm}
\definecolor{linkblue}{RGB}{8,48,107}

\begin{document}

\title{A Model-Free Multi-Tracer Probe of Cosmic Geometry and Growth}

\author{Hanyu Zhang}
 \email{hanyu.zhang@uwaterloo.ca}
\affiliation{Department of Physics and Astronomy, University of Waterloo, Waterloo, Ontario N2L 3G1, Canada}
\affiliation{Waterloo Centre for Astrophysics, University of Waterloo, Waterloo, Ontario N2L 3G1, Canada}
\author{Will J. Percival}
\affiliation{Department of Physics and Astronomy, University of Waterloo, Waterloo, Ontario N2L 3G1, Canada}
\affiliation{Waterloo Centre for Astrophysics, University of Waterloo, Waterloo, Ontario N2L 3G1, Canada}
\affiliation{Perimeter Institute for Theoretical Physics, Waterloo, Ontario N2L 2Y5, Canada}
\author{Cheng Zhao}
\affiliation{Department of Astronomy, Tsinghua University, Beijing 100084, China}
\date{November 10, 2026}

\begin{abstract}
We present a new method for jointly measuring Alcock--Paczy\'nski geometry and redshift-space distortions from the relative angular clustering of two galaxy populations. The method isolates their relative angular response without modeling the common matter-spectrum shape, while accounting for leading nonlinear effects that differ between the populations. It benefits from multi-tracer sample-variance cancellation and requires neither a calibrated standard ruler nor a specific cosmological model. Using 1000 realizations of DESI-like LRG and ELG mocks at $z=0.95$ in periodic boxes of side $2\,h^{-1}\,\mathrm{Gpc}$, we recover the AP geometry with negligible bias relative to single-realization statistical uncertainties. The growth-sensitive RSD parameter $\beta=f/b$ is constrained with precision comparable to full-shape analyses of the same data, while the AP measurement provides a complementary geometric check on standard BAO results.
\end{abstract}
\maketitle

\section{Introduction}

Observational cosmology typically relies on data that depends on several physical processes requiring complicated models in order to set constraints~\cite{2020A&A...641A...6P,2025JCAP...02..021A,2025PhRvD.112h3515A,2025JCAP...09..008A,2022PhRvD.105b3520A}. For example, to recover the rate of growth from observed redshift-space distortions in galaxy surveys standard methods model the full 3-dimensional clustering signal~\cite{2017MNRAS.470.2617A,2021PhRvD.103h3533A,2025JCAP...09..008A}. This coupling of physics makes understanding tensions between experiments particularly difficult~\cite{2022ApJ...934L...7R,2021A&A...646A.140H}. An alternative approach is to simplify the information extracted from an experiment, to try to isolate a single physical process. Examples include isolating the gravitational imprint of the baryon fraction~\cite{2026PhRvD.114d3545C} and combining clustering and lensing in the $E_G$ statistic to test gravity~\cite{2007PhRvL..99n1302Z}, providing targeted physical measurements complementary to full fits.

A particularly simple test of cosmic evolution is provided by the Alcock--Paczy\'nski (AP) effect~\cite{1979Natur.281..358A}. Armed with knowledge that a particular objects or feature expands with the expansion of the Universe, is spherical, and exists within isotropic universe, we can measure $D_M(z)H(z)$. This combination of the transverse comoving distance and expansion rate to the object constrains the relative size across and along the line of sight after converting from the angular extent of the object and the redshift difference across it. Adopting an incorrect value of $D_M(z)H(z)$ distorts radial and transverse separations differently, making statistically isotropic structure appear anisotropic. This provides a particularity clean geometrical cosmological measurement when applied to Baryon Acoustic Oscillations (BAO)~\cite{1998ApJ...504L..57E,2003ApJ...594..665B,2003ApJ...598..720S,2005ApJ...633..560E,2005MNRAS.362..505C,2025JCAP...04..012A,2025PhRvD.112h3515A} and, to a lesser extent, voids~\cite{2012ApJ...754..109L,2019PhRvD.100b3504N}.

Converting measured redshifts to distances leads to systematically incorrect redshifts due to the presence of peculiar velocities in addition to the Hubble flow. This leads to an anisotropy in the observed, redshift-space galaxy field that includes these redshift-space distortions (RSD)~\cite{1987MNRAS.227....1K,1998ASSL..231..185H}. Because the peculiar velocities depend on the growth of structure, their measurement provide a test of General Relativity on cosmological scales~\cite{2001Natur.410..169P,2008Natur.451..541G}. However, the extraction of both RSD and AP signals from the observed clustering of galaxies requires a model of the underlying clustering~\cite{1996MNRAS.282..877B}. So called full-shape analyses provide this model, typically using the EFT-based approach~\cite{2012JCAP...07..051B,2012JHEP...09..082C,2020JCAP...05..042I}, and jointly extract shape information as well as the AP and RSD signals in order to jointly constrain the galaxy power spectrum, cosmic geometry and the growth of structure~\cite{2025JCAP...09..008A}.

In Section~\ref{sec:theory}, we consider an approach that uses multiple tracers to measure geometry and growth without modeling the power spectrum. We start by showing that the ratio of two power spectra for different tracer populations can be modeled quite simply in the quasi-linear regime. Here, the dominant terms are from the damping of the BAO and full-shape signals, and can be modeled in the same way as is typically applied when making BAO measurements~\cite{2007ApJ...665...14S,2024MNRAS.534..544C}. Using only the ratio retains the benefit of multi-tracer analyses, which allow relative bias and RSD parameters to be constrained with reduced sample variance~\cite{2009PhRvL.102b1302S,2009JCAP...10..007M,2013MNRAS.432..318A, 2019JCAP...06..030A}. We demonstrate this approach in Section~\ref{sec:mocks}, by making AP and RSD measurements using mock catalogs drawn from simulations within periodic cubic boxes with a fixed line of sight. Finally, we discuss our results in Section~\ref{sec:discussion}.

\section{Theory}
\label{sec:theory}

In the following, we adopt the following convention: $(k,\mu)$ are the wavenumber and direction cosine to the line of sight for general theoretical expressions. Because of the AP effect, we have to be careful when describing observational measurements. Here we use $(k_{\rm obs},\mu_{\rm obs})$ for observed coordinates measured assuming a fiducial cosmology to convert redshifts to comoving distances, and $(k',\mu')$ for the corresponding coordinates as if we had used the true cosmology to convert redshifts to distances. This follows the convention in, for example, \cite{2025JCAP...04..012A}.

For populations tracing the same matter field, the redshift-space density contrasts in the linear limit are
\begin{equation}
 \delta_i^s(\boldsymbol{k})=(b_i+f\mu^2)\delta_{\rm m}(\boldsymbol{k})+\epsilon_i(\boldsymbol{k}),
 \label{eq:kaiser}
\end{equation}
where $b_i$ is the linear bias, $f=d\ln D/d\ln a$ is the logarithmic growth rate, and $\epsilon_i$ is stochastic noise uncorrelated with matter~\cite{1987MNRAS.227....1K,2009JCAP...10..007M}. The noise-subtracted auto-power is $P_i^{\rm lin}(k,\mu)=(b_i+f\mu^2)^2P_{\rm m}(k)$, where $P_{\rm m}$ is the linear matter power spectrum. Denoting the measured noise-subtracted auto-powers by $P_i^{\rm obs}$, our observable is
\begin{equation}
 y(k_{\rm obs},\mu_{\rm obs})\equiv\ln\frac{P_1^{\rm obs}(k_{\rm obs},\mu_{\rm obs})}{P_2^{\rm obs}(k_{\rm obs},\mu_{\rm obs})}.
 \label{eq:ratio}
\end{equation}

The measured power spectra satisfy $P_i^{\rm obs}(k_{\rm obs},\mu_{\rm obs})=J^{\rm AP}P_i^{\rm true}(k',\mu')$, where the scaling $J^{\rm AP}=\mathrm{d}V^{\rm fid}/\mathrm{d}V^{\rm true}$ accounts for the volume mismatch. This factor is common to both tracers and cancels exactly in their ratio. Because we work in observed coordinates when modeling $y(k_{\rm obs},\mu_{\rm obs})$, we do not use the mapping between $k'$ and $k_{\rm obs}$ \footnote{For reference this is given in, for example, equation 4.2 of \cite{2025JCAP...04..012A}.}. The remaining AP remapping is described by the coordinate change
\begin{equation}
 \begin{aligned}
 \alpha_{\rm AP}&=\frac{D_M^{\rm fid}(z)H^{\rm fid}(z)}{D_M(z)H(z)},\\
 \mu'^2&=\frac{\mu_{\rm obs}^2/\alpha_{\rm AP}^2}{1+(\alpha_{\rm AP}^{-2}-1)\mu_{\rm obs}^2}.
 \end{aligned}
 \label{eq:mumap}
\end{equation}
Defining $B=b_1/b_2$ and $\beta=f/b_2$, the common matter spectrum and volume factor cancel in the linear bias and RSD limit, leaving an estimator for the observable
\begin{equation}
 \begin{aligned}
 A(\mu_{\rm obs};\alpha_{\rm AP},B,\beta)&\equiv
   \left\langle y^{\rm lin}(k_{\rm obs},\mu_{\rm obs})\right\rangle\\
 &=2\ln\frac{B+\beta\mu'^2}{1+\beta\mu'^2},
 \end{aligned}
 \label{eq:angular}
\end{equation}
This angular mapping is exact in $\alpha_{\rm AP}$ and independent of isotropic dilation. Distinct biases and nonzero RSD allow the angular shape to constrain all three parameters; measuring $f$ separately requires a bias calibration. The common density realization also enables multi-tracer sample-variance cancellation in the ratio, with exact cancellation in the noiseless deterministic limit.

We consider two corrections to extend the Kaiser model to quasi-linear scales. Schematically, we write the redshift-space power of tracer $i$ as
\begin{equation}
P_i^{\rm true}(k,\mu) \simeq P_i^{\rm lin}(k,\mu)
\bigl[1+\Delta_i^{\rm nl}(k,\mu)+\Delta_i^{\rm osc}(k,\mu)\bigr].
\label{eq:quasi}
\end{equation}
Here $\Delta_i^{\rm nl}$ describes corrections beyond the Kaiser limit from finite-scale bias and velocity dispersion, while $\Delta_i^{\rm osc}$ describes the modification of the oscillatory component by BAO broadening.

We account for $\Delta_i^{\rm nl}$ through the leading analytic correction to $y$~\cite{2004PhRvD..70h3007S}. A spatial derivative expansion of tracer responses contains terms such as $\nabla^2\delta_{\rm m}$, which generate contributions proportional to $k^2\delta_{\rm m}$~\cite{2009JCAP...08..020M,2018PhR...733....1D}. Writing $P_i^{\rm true}(k,\mu)/P_i^{\rm lin}(k,\mu)=1+g_i(\mu)k^2+\cdots$ and evaluating at $(k',\mu')$ gives $y=A+[g_1(\mu')-g_2(\mu')]k'^2+\cdots$. Since $k'=G(\mu_{\rm obs})k_{\rm obs}$, AP remapping is absorbed into $d(\mu_{\rm obs})=G^2(\mu_{\rm obs})[g_1(\mu')-g_2(\mu')]$, yielding $y=A+d(\mu_{\rm obs})k_{\rm obs}^2+\cdots$.

To describe $\Delta_i^{\rm osc}$, we begin with BAO broadening by large-scale bulk motions~\cite{2007ApJ...664..660E,2015PhRvD..92d3514B}. Splitting $P_{\rm lin}=P_{\rm nw}+P_{\rm w}$, the leading infrared-resummed spectrum is~\cite{2015JCAP...02..013S,2016JCAP...03..057V,2016JCAP...07..028B,2018JCAP...07..053I}
\begin{equation}
 P_i^{\rm IR,LO}=(b_i+f\mu^2)^2\left[P_{\rm nw}(k)+e^{-k^2\Sigma_{\rm IR}^2(\mu)}P_{\rm w}(k)\right],
 \label{eq:ir}
\end{equation}
where $\Sigma_{\rm IR}^2(\mu)$ encodes the variance of relative bulk displacements at BAO separations, with all quantities evaluated at the tracer redshift. This leading damping is common to both tracers and cancels in their ratio. We describe tracer-dependent departures from this common response using effective damping widths $\Sigma_i^2(\mu)$. With $O=P_{\rm w}/P_{\rm nw}$ and $E_i=e^{-k^2\Sigma_i^2}$, the intrinsic oscillatory contribution is
\begin{equation}
 \Delta y_{\rm w}^{\rm true}(k,\mu)=\ln\frac{1+E_1O(k)}{1+E_2O(k)}\simeq-k^2\Delta\Sigma^2\frac{\bar E O(k)}{1+\bar E O(k)},
 \label{eq:differential_wiggle}
\end{equation}
where $\Delta\Sigma^2=\Sigma_1^2-\Sigma_2^2$, $\bar\Sigma^2=(\Sigma_1^2+\Sigma_2^2)/2$, and $\bar E=e^{-k^2\bar\Sigma^2}$. The second line retains first order correction in $k^2\Delta\Sigma^2$. Expanding each damping factor as $E_i\simeq1-k^2\Sigma_i^2$ and retaining the leading term in the wiggle amplitude gives $\Delta y_{\rm w}^{\rm true}\simeq-k^2\Delta\Sigma^2 O(k)$. The observed contribution is $\Delta y_{\rm w}^{\rm true}(k',\mu')$; absorbing $G^2$ into its amplitude gives a term proportional to $k_{\rm obs}^2O(k')$.

AP remapping or a mismatch in the template acoustic scale can displace the oscillations. A logarithmic scale displacement $\eta$ gives $O(e^\eta k_{\rm obs})=O(k_{\rm obs})+\eta\,dO(k_{\rm obs})/d\ln k_{\rm obs}+\cdots$, provided the wiggle displacement is small compared with its spacing. Combining the analytic and oscillatory corrections, with the rescaling of $k'^2$ absorbed into the free amplitudes, gives our model
\begin{equation}
 \begin{aligned}
 y(k_{\rm obs},\mu_{\rm obs})={}&A(\mu_{\rm obs})+d(\mu_{\rm obs})k_{\rm obs}^2\\
 &+c(\mu_{\rm obs})k_{\rm obs}^2O(k_{\rm obs})\\
 &+u(\mu_{\rm obs})k_{\rm obs}^2\frac{dO(k_{\rm obs})}{d\ln k_{\rm obs}}\\
 &+\mathcal R(k_{\rm obs},\mu_{\rm obs}).
 \end{aligned}
 \label{eq:scale}
\end{equation}
We find that any degeneracies with the AP and RSD parameters are weak, and fit $d$, $c$, and $u$ freely at each observed angle, keeping $O$ and its derivative fixed at $k_{\rm obs}$. Only a fiducial oscillatory shape is supplied to guide the split in damping terms. The remainder $\mathcal R$ includes differences in the nonlinear responses of the two tracers beyond the retained terms, higher-order phase corrections, and any residual stochastic contributions, whose importance sets the usable scale range through mock tests. All retained corrections vanish as $k_{\rm obs}\to0$, so our target can also be considered as the extrapolated intercept $A(\mu_{\rm obs})$.

Because the desired cosmological information only affects $A(\mu_{\rm obs})$, we adopt a 2-stage fitting procedure, first fitting $y(k_{\rm obs},\mu_{\rm obs})$ to extract $A(\mu_{\rm obs})$ and then performing a cosmological fit to $A(\mu_{\rm obs})$.

\section{Application to mock data}
\label{sec:mocks}

\begin{figure}
    \centering
    \includegraphics[width=\linewidth]{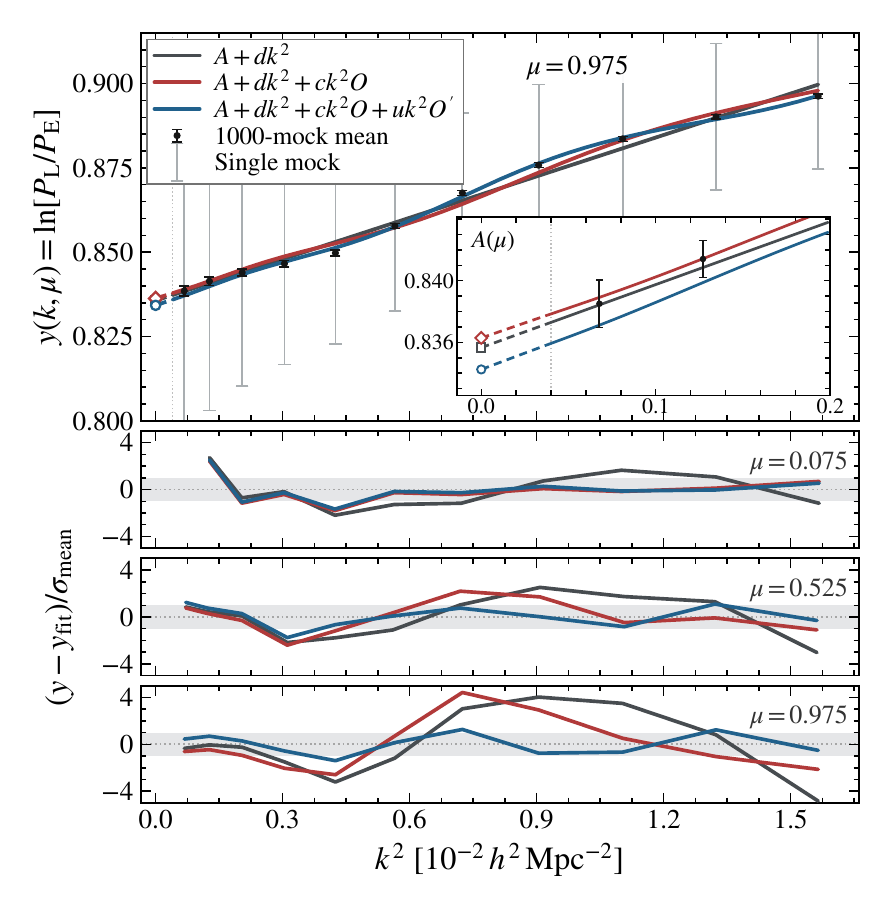}
    \caption{Fits to $y(k,\mu)$ at $\alpha_{\rm AP}=1$ over $0.02\leq k\leq0.13\,h\,\mathrm{Mpc}^{-1}$. Top: the 1000-mock mean at $\mu=0.975$, with mean errors in black and single-mock scatter in gray. Curves show the three models in the legend; dashed extensions reach the intercepts at $k=0$, enlarged in the inset. Lower panels: residuals at three angles, divided by the mean standard error; gray bands mark $\pm1$. Here $O'=dO/d\ln k$.}
    \label{fig:method}
\end{figure}

We use $N_{\rm mock}=1000$ realizations of LRG and ELG EZmocks~\cite{2015MNRAS.446.2621C} at $z=0.95$, with clustering similar to the corresponding DESI samples but higher number densities, $\bar n_{\rm L}\simeq8.6\times10^{-4}\,h^3\,\mathrm{Mpc}^{-3}$ and $\bar n_{\rm E}\simeq2.1\times10^{-3}\,h^3\,\mathrm{Mpc}^{-3}$. Each realization contains both populations in a common periodic cube of side $2\,h^{-1}\,\mathrm{Gpc}$, with a fixed line of sight. Here tracers 1 and 2 denote LRGs and ELGs, respectively, with auto-powers $P_{\rm L}$ and $P_{\rm E}$, so $B=b_{\rm LRG}/b_{\rm ELG}$ and $\beta=f/b_{\rm ELG}$. We measure redshift-space auto- and cross-power spectra with \texttt{pypower}~\cite{2017JCAP...07..002H}, using a $512^3$ mesh, triangular-shaped-cloud assignment, and interlacing~\cite{2016MNRAS.460.3624S}. Measurements use $\Delta k=0.005\,h\,\mathrm{Mpc}^{-1}$ and 100 uniform bins in $|\mu|$. Before forming the logarithmic ratio, we average the powers with mode-count weights into $\Delta k=0.01\,h\,\mathrm{Mpc}^{-1}$ and 20 uniform angular bins, retaining $k\geq0.02\,h\,\mathrm{Mpc}^{-1}$.

We extract $A(\mu)$ by fitting the scale dependence of $y(k,\mu)$ with Eq.~\eqref{eq:scale}, allowing $A$, $d$, $c$, and $u$ to vary freely in each angular bin. The fits use the full covariance between radial bins at each angle, estimated from the 1000 mocks. The oscillatory template and its derivative are fixed functions of observed $k$. We then fit the recovered $A(\mu)$ with Eq.~\eqref{eq:angular} to constrain $\alpha_{\rm AP}$, $\beta$, and $B$.

\begin{table}
\setlength{\tabcolsep}{2pt}
\begin{ruledtabular}
\begin{tabular*}{\linewidth}{@{\extracolsep{\fill}}cccc@{}}
$k_{\max}$ & $A+dk^2$ & $A+dk^2+ck^2O$ & $A+dk^2+ck^2O+uk^2O'$ \\
\hline
0.08 & 1.09 & 1.08 & 1.00 \\
0.10 & 2.26 & 1.68 & 0.95 \\
0.12 & 2.37 & 2.08 & 1.22 \\
0.13 & 4.03 & 2.35 & 1.20 \\
0.14 & 5.70 & 2.27 & 1.71 \\
0.15 & 6.50 & 2.84 & 2.98 \\
\end{tabular*}
\end{ruledtabular}
\caption{Reduced $\chi^2$ for fits to the logarithmic power ratio $y(k,\mu)$ constructed from the mean power spectra of 1000 mocks, with matching fiducial and true cosmologies ($\alpha_{\rm AP}=1$). We use $k_{\min}=0.02$ and $\Delta k=0.01$, with all wavenumbers in $h\,\mathrm{Mpc}^{-1}$. Here $\chi^2_{\rm red}=\chi^2/(N_{\rm data}-N_{\rm par})$ and $O'=dO/d\ln k$.}
\label{tab:radial_fits}
\end{table}

Table~\ref{tab:radial_fits} compares fits to the logarithmic power ratio constructed from the mean power spectra of 1000 mocks, using different correction terms and upper scale cuts. The smooth $k^2$ correction alone provides a good fit up to $k_{\max}=0.08\,h\,\mathrm{Mpc}^{-1}$, while including both oscillatory corrections in Eq.~\eqref{eq:scale} extends the usable range to $k_{\max}=0.13\,h\,\mathrm{Mpc}^{-1}$. Beyond this range, the fit deteriorates rapidly, indicating that contributions contained in $\mathcal R$ can no longer be neglected at the precision of the ensemble mean. We therefore adopt $k_{\max}=0.13\,h\,\mathrm{Mpc}^{-1}$ for our baseline analysis.

Figure~\ref{fig:method} reveals the angular dependence of these corrections for fits with $k_{\max}=0.13\,h\,\mathrm{Mpc}^{-1}$. Although the smooth $k^2$ term captures the broad trend, oscillatory residuals remain. The $k^2O(k)$ term reduces this structure at low $\mu^2$, while the derivative term $k^2\,dO/d\ln k$ becomes particularly important at higher $\mu^2$, where the amplitude correction alone leaves substantial residuals. Including both oscillatory terms reduces the residuals to a level comparable to the uncertainties of the mean. Their effect is small relative to single-realization scatter, yet they alter the extrapolated intercepts, demonstrating why a sufficiently accurate finite-scale description matters for recovering $A(\mu)$.

\begin{figure}
    \centering
    \includegraphics[width=\linewidth]{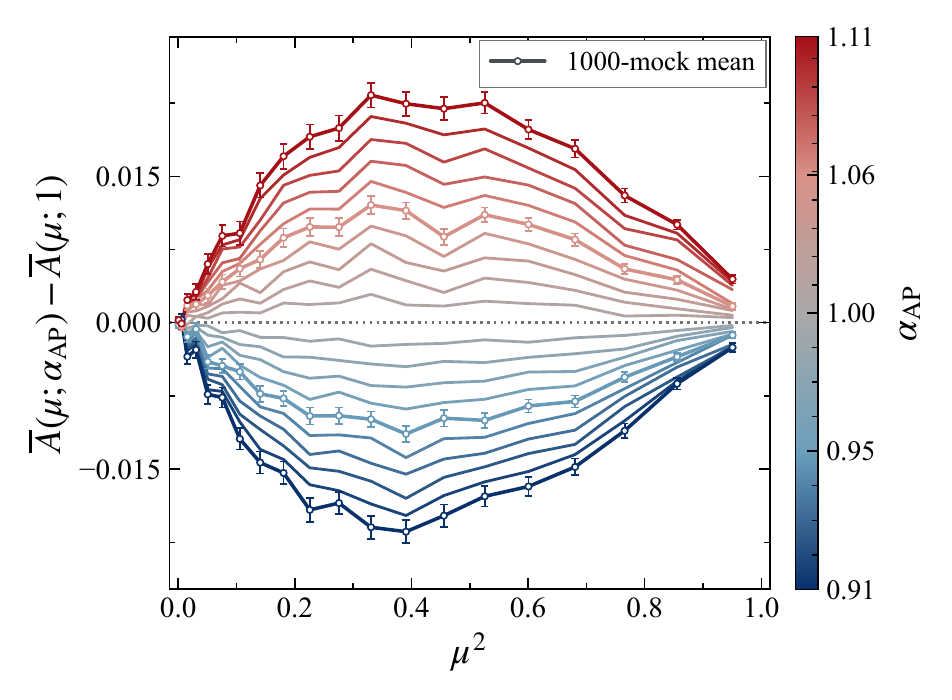}
    \caption{AP response of $A(\mu)$ extracted from the mean power spectra of 1000 mocks. Curves show the change relative to $\alpha_{\rm AP}=1$, with colors indicating the injected AP parameter. Error bars on selected curves show the uncertainty of the mean response.}
    \label{fig:ap}
\end{figure}

We next test the response of the extracted $A(\mu)$ to AP distortions by constructing 21 geometries with $\alpha_{\rm AP}^{-1}=0.90,0.91,\ldots,1.10$. For each realization, we rescale the redshift-space positions by $\alpha_{\rm AP}^{1/3}$ perpendicular to the line of sight and $\alpha_{\rm AP}^{-2/3}$ along it, applying the same factors to the box dimensions. This preserves the volume while changing the apparent anisotropy. We repeat the power-spectrum measurements and intercept extraction for each geometry. Figure~\ref{fig:ap} shows the change in the intercepts extracted from the mean powers, $\Delta A(\mu)=A(\mu;\alpha_{\rm AP})-A(\mu;1)$. The response grows with the applied distortion and reverses sign across $\alpha_{\rm AP}=1$, with the largest changes at intermediate angles, as expected from the angular remapping in Eq.~\eqref{eq:angular}.

We infer $\alpha_{\rm AP}$, $\beta$, and $B$ by fitting the recovered intercepts with Eq.~\eqref{eq:angular}, using a Gaussian likelihood with the full angular covariance $C_A$ estimated from the 1000 individually fitted mock realizations. We use $C_A$ for single-realization uncertainties and $C_A/1000$ for the ensemble mean, applying corrections to the precision matrix and parameter uncertainties to allow for covariance matrix errors~\cite{2007A&A...464..399H,2014MNRAS.439.2531P}. We sample the joint posterior with \texttt{pocoMC}~\cite{2022MNRAS.516.1644K,2022JOSS....7.4634K}, allowing all three parameters to vary.

\begin{figure}
    \centering
    \includegraphics[width=\linewidth]{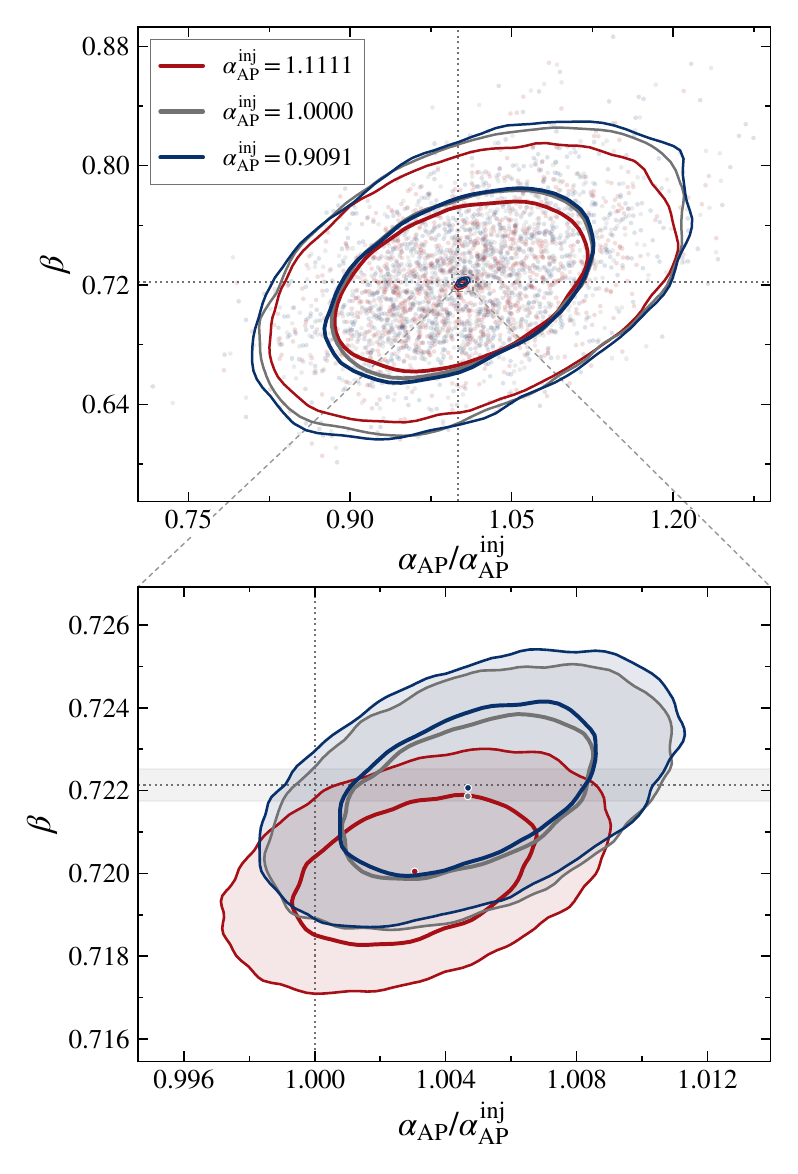}
    \caption{Recovery of $\alpha_{\rm AP}$ and $\beta$ for three injected geometries, marginalizing over $B$. Top: $68\%$ and $95\%$ posterior contours from fits to the mean with single-realization covariance $C_A$, overlaid on individual best fits. The small contours use $C_A/1000$ and are enlarged below; points there mark the mean-data best fits. Dotted lines mark exact AP recovery and $\beta_{\rm ref}\simeq0.722$, obtained from the real-space ELG bias over $50$--$70\,h^{-1}\mathrm{Mpc}$. The gray band shows its statistical uncertainty.}
    \label{fig:recovery}
\end{figure}

Figure~\ref{fig:recovery} demonstrates accurate recovery for injected geometries $\alpha_{\rm AP}=1/1.1$, $1$, and $1/0.9$, marginalizing over $B$. The mean fits recover the AP parameter with fractional offsets below $0.5\%$, less than $0.1$ times the single-realization statistical uncertainty. The recovered $\beta$ values remain within $0.3\%$ of the reference $\beta_{\rm ref}\simeq0.722$ inferred from the real-space ELG bias. The distribution of individual-mock best fits closely follows the shape and extent of the posterior contours obtained from the mean data with single-realization covariance, supporting the estimated statistical uncertainties. The enlarged mean-precision contours resolve the small residual offsets that are negligible at single-realization precision.

We additionally test the estimator on 64 synthetic spectra generated with \texttt{velocileptors}~\cite{2020JCAP...07..062C}, using nuisance configurations drawn from the full posterior of a joint LRG--ELG EFT fit to the mock mean at fixed cosmology, with single-realization covariance and $k_{\max}=0.20\,h\,\mathrm{Mpc}^{-1}$, following the physical-basis parameterization described in \cite{2025JCAP...01..138M}. These synthetic spectra sample a range of physically motivated nonlinear tracer responses, providing a complementary theoretical cross-check of our mock-based validation. Applying our baseline setup recovers $\alpha_{\rm AP}$ within $0.1\sigma$ for every tested configuration. The median $\beta$ offset is $-0.30\sigma$, with a central 68\% range of $[-0.83,+0.10]\sigma$, where $\sigma$ denotes the estimated single-realization uncertainty. The synthetic spectra include residual stochastic power beyond the subtracted Poisson contribution, and our estimator still recovers the AP parameter accurately in these cases. Removing these explicit stochastic contributions, while retaining all nonlinear-bias terms, reduces the median $\beta$ offset to $-0.15\sigma$.

\begin{figure}
    \centering
    \includegraphics[width=\linewidth]{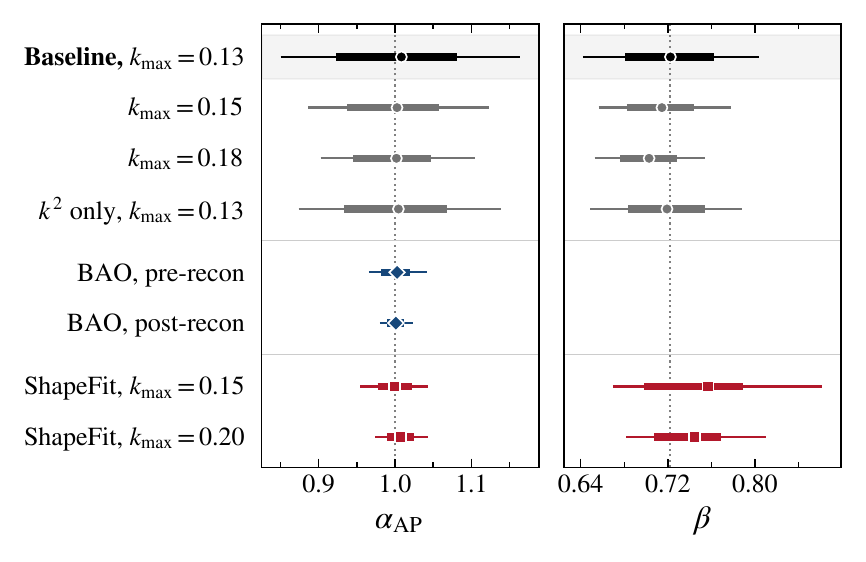}
    \caption{Posterior means and $68\%$ (thick) and $95\%$ (thin) shortest credible intervals for fits to the 1000-mock mean with single-realization covariances. Black denotes the baseline, gray its model and scale-cut variants, blue BAO, and red ShapeFit. Dotted lines mark $\alpha_{\rm AP}=1$ and $\beta_{\rm ref}\simeq0.722$. Values of $k_{\max}$ are in $h\,\mathrm{Mpc}^{-1}$.}
    \label{fig:constraint}
\end{figure}
   
For a single realization, our baseline setup yields fractional uncertainties of approximately $8.0\%$ in $\alpha_{\rm AP}$ and $5.7\%$ in $\beta$, using posterior standard deviations normalized by their reference values. Figure~\ref{fig:constraint} compares alternative fitting choices. Increasing $k_{\max}$ reduces the scatter of the extracted $A(\mu)$ and tightens the constraints: the corresponding uncertainties become $(6.1\%,4.3\%)$ at $k_{\max}=0.15\,h\,\mathrm{Mpc}^{-1}$ and $(5.2\%,3.6\%)$ at $k_{\max}=0.18\,h\,\mathrm{Mpc}^{-1}$. Retaining only the smooth $k^2$ correction at $k_{\max}=0.13\,h\,\mathrm{Mpc}^{-1}$ gives $(6.8\%,4.9\%)$. For all these choices, the $68\%$ credible intervals contain the injected $\alpha_{\rm AP}$ and the bias-based reference for $\beta$. Nevertheless, the posterior mean of $\beta$ decreases from $0.722$ to $0.715$ and $0.703$ as $k_{\max}$ increases. Together with the deteriorating radial fits in Table~\ref{tab:radial_fits}, this trend supports keeping the more conservative baseline despite the tighter statistical constraints available at higher $k_{\max}$. The $k^2$-only model $k_{\max}=0.13\,h\,\mathrm{Mpc}^{-1}$ also recovers both parameters accurately within single-realization uncertainties, suggesting that the additional oscillatory corrections may not be necessary at this statistical precision.

We compare our method with standard BAO and ShapeFit analyses applied to the same mock ensemble, following the DESI analysis prescriptions~\cite{2025JCAP...04..012A,2024MNRAS.534..544C,2021JCAP...12..054B,2025JCAP...01..134M,2025JCAP...01..138M}. The BAO fits use the correlation-function monopole and quadrupole of the combined LRG+ELG sample before and after reconstruction~\cite{2007ApJ...664..675E}. ShapeFit jointly fits the LRG and ELG auto-power monopoles and quadrupoles, $P_0$ and $P_2$, with a covariance that includes correlations between the two tracers; the LRG--ELG cross-power spectrum is not included in the fitted data vector. Using single-realization covariances, BAO yields $\alpha_{\rm AP}$ precisions of $1.9\%$ before reconstruction and $1.1\%$ after reconstruction. Although BAO provides substantially tighter geometric constraints, our method offers a complementary check that does not require a calibrated standard ruler. ShapeFit gives uncertainties of $(2.3\%,7.0\%)$ in $(\alpha_{\rm AP},\beta)$ at $k_{\max}=0.15\,h\,\mathrm{Mpc}^{-1}$ and $(1.8\%,4.6\%)$ at $k_{\max}=0.20\,h\,\mathrm{Mpc}^{-1}$. Our baseline $\beta$ precision of $5.7\%$ is therefore comparable to that of the full-shape analysis, despite using a more conservative scale range and extracting the information from relative angular clustering without fitting the broadband matter-spectrum shape. For these mocks, the baseline $\beta$ estimate also lies closer to the bias-based reference, with a fractional offset below $0.1\%$, compared with approximately $3$--$5\%$ for the ShapeFit configurations.

\section{Discussion}
\label{sec:discussion}

We have presented a new method that jointly constrains AP geometry and the growth-sensitive RSD parameter $\beta$ without imposing a specific cosmological model such as $\Lambda$CDM, or having to define the power spectrum shape. Comparing the angular clustering of populations that trace the same density field enables multi-tracer sample-variance cancellation, providing precise constraints from their relative response. The mock tests achieve a $\beta$ precision comparable to that of full-shape analyses of the same data, while requiring neither a calibrated standard ruler nor detailed modeling of the power spectrum shape. Note that in the mock samples tested, the two galaxy populations both covered the full volume. For samples with only partial overlap the improvement from multi-tracer sample variance cancellation will be weaker. This combination of statistical power and limited cosmological assumptions makes relative angular clustering a valuable probe of geometry and growth.

The geometric measurement provides an alternative to AP constraints from anisotropic BAO, using the relative angular response of the tracers rather than the acoustic scale. An important difference from the full-shape comparison lies in the angular compression: the ShapeFit benchmark uses the monopole and quadrupole, whereas our estimator retains 20 angular bins. This finer sampling can preserve information about the relative tracer response that is lost when clustering is compressed into only these two multipoles, helping exploit the multi-tracer sensitivity to $\beta$.

We plan to apply the method to overlapping LRG and ELG samples in DESI, accounting for survey-window mixing and tracer selection and validating the estimator with realistic survey mocks. Larger volumes and denser overlapping tracer samples can strengthen the statistical gains from multi-tracer sample-variance cancellation. The DESI-1B extension and proposed DESI-II survey~\cite{2022arXiv220903585S} therefore offer promising opportunities for this approach to become an important complementary probe of cosmic geometry and growth.

\begin{acknowledgments}
We thank Fei Ge and Yin Li for useful conversations. 
WP acknowledges the support of the Government of Canada's New Frontiers in Research Fund (NFRF), [NFRFE-2025-00329], the Natural Sciences and Engineering Research Council of Canada (NSERC), [RGPIN-2025-03931] and from the Canadian Space Agency. 
Research at Perimeter Institute is supported in part by the Government of Canada through the Department of Innovation, Science and Economic Development Canada and by the Province of Ontario through the Ministry of Colleges and Universities.
This research was enabled in part by support provided by Compute Ontario (computeontario.ca) and the Digital Research Alliance of Canada (alliancecan.ca).
\end{acknowledgments}

\bibliographystyle{apsrev4-2}
\bibliography{references}
\end{document}